\documentclass{nature2}
\usepackage{graphicx}
\usepackage[usenames]{color}
\usepackage{xcolor}
\usepackage[export]{adjustbox}

\usepackage{amsmath}
\usepackage{amssymb}

\title{Frustration-driven diversity of unconventional spin textures in local easy-plane ferromagnets}

\author{Samuel L. Allen$^1$ and Andrew L. Goodwin$^{1,\ast}$}

\begin{document}

\maketitle

\begin{affiliations}
 \item Inorganic Chemistry Laboratory, Department of Chemistry, University of Oxford, Oxford, UK
\end{affiliations}

\begin{abstract}

Geometric frustration, where interactions between magnetic degrees of freedom are incompatible with their interaction geometry, is ubiquitous in magnetism. Many exotic phenomena emerge in such systems: spin liquids and spin ices are the best-known examples. Typically, frustration arises in simple models from effectively antiferromagnetic interactions between Ising or Heisenberg spins on a small number of known frustrated lattices. Here we demonstrate using Monte Carlo simulations and mean-field theory that local easy-plane spin models on a set of simple lattices with uniform, isotropic, nearest-neighbour ferromagnetic interactions exhibit frustration. By varying the geometry of the local easy-planes, we demonstrate that this frustration can drive the formation of an unexpectedly diverse range of magnetic phases of varying dimensionality from zero to three. These include a magnetic Truchet tiling with sub-extensive entropy, spontaneously assembled magnetic rod packings, and emergent independent collective moments (zero dimensional order). The work provides a crystallographic design principle to achieve these exotic states, and discusses how this may be used to engineer compass frustration. This motivates the search for experimental realisations of frustrated easy-plane (XY) ferromagnets, as well as mappings to non-magnetic phenomena where FM-XY models might shed light on other exotic states of matter.

\end{abstract}


In a geometrically frustrated magnet, the interaction geometry prevents the simultaneous minimisation of all local interaction energies \cite{moessner2006, balents2010}. This effect leads to degeneracy or near-degeneracy of states at low temperatures, which are typically dominated by disordered or partially ordered states rather than the uniquely constrained, ordered ground state of non-frustrated systems. Such systems, even when comprised of classical spins, display a variety of exotic physics, from hidden order transitions to emergent gauge fields and magnetic monopoles \cite{paddison2015,bramwell2001,henley2010,castelnovo2008,harris1997}. Frustrated spin models, consisting as they do of coupled vector degrees of freedom, find use in many disparate areas of physics and materials science from fundamental crystallography to biophysics \cite{cairns2016,fukuda2011,shi1998,price1983,schneidman2006}, and frustrated magnets themselves have potential applications in ultra-dense information storage and magnetocaloric cooling that make understanding their properties pertinent to modern technological challenges \cite{skjaervo2019,zhitomirsky2003}. Furthermore, the lack of periodic magnetic symmetry and conventional critical behaviour in some frustrated magnets makes the study of their local structure and thermodynamic properties a significant frontier in fundamental statistical and condensed matter physics.


One can easily envisage how \textit{antiferromagnetic} (AFM) interactions might be geometrically frustrated for any spin symmetry, as in the canonical cases of the triangular or pyrochlore antiferromagnets, because of the difficulty in distributing ordering patterns with even periods over plaquettes with an odd number of sites [Fig.~1(a)] \cite{balents2010}. It is somewhat harder to see that frustration might also arise from ferromagnetic (FM) interactions. In the Heisenberg case it plainly cannot: the $SO(3)$ symmetry will always allow the system to satisfy the FM bonds in an arbitrary direction. The same is true of the global $\mathcal{Z}_2$ symmetry in the uniaxial Ising case. However, it is widely known that where multiple local Ising axes exist, ferromagnetic interactions can be frustrated, as in the famous spin-ice models [Fig.~1(b)] \cite{bramwell2001, bramwell1998, cornelius2001,redpath2010,harris1997}. This begs the question of whether a systematic study of local easy-plane (XY) spin models, which one might naively expect to act like the Heisenberg case, might reveal complex frustrated behaviour comparable to Ising models. The motivation to systematically examine this question comes from numerous fields, as a continuous internal degree of freedom represented by an XY spin can represent, for example, the orientation of molecules in rotator phases \cite{ungar1985}, phases in coupled superconducting grains \cite{ciria1999}, phase shifts in columnar phases \cite{cairns2016,hebert1996}, orbital degrees of freedom \cite{brink2004}, and polyhedral tilts \cite{artyukhin2014}, as well as magnetic spins \cite{simonov2020}. Our study reveals that not only do these models exhibit frustration, but that it has a character distinct from both the topology-induced frustration found in AFM triangle- and tetrahedron-containing lattices and anisotropy-induced frustration in spin ices. The distinction in the latter case is that frustration arises from selective coupling of different components of the spin, rather than from reversal of the sign of the effective interaction constant \cite{moessner1998}.


\begin{figure}
    \centering
    \includegraphics{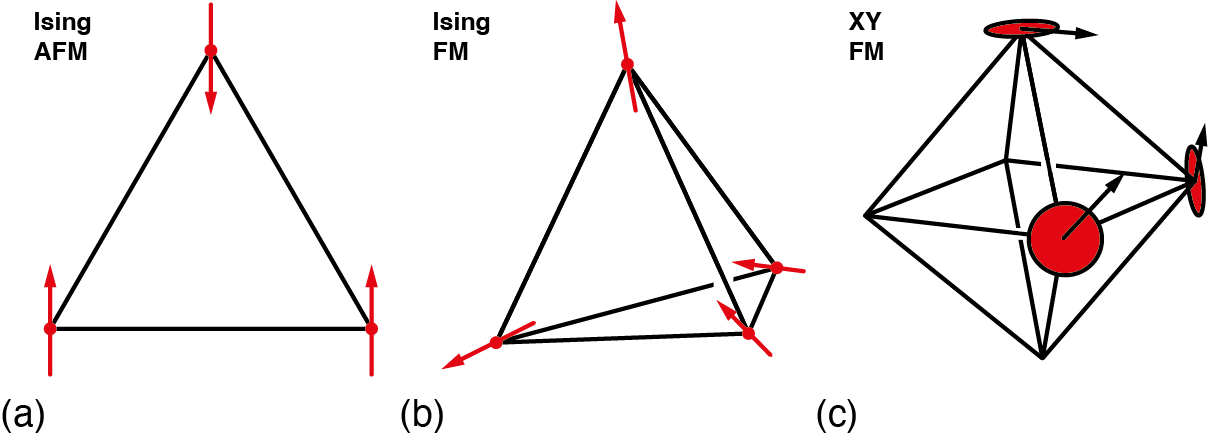}
    \caption{\scriptsize \textbf{Geometric frustration arises in ferromagnetic XY models.} \textbf{(a)} The canonical triangular Ising antiferromagnet (TIA) has an accidental degeneracy owing to the arbitrary sign of one of the antiferromagnetically coupled spins: one of the six resulting degenerate ground states is pictured. \textbf{(b)} The pyrochlore ice has a similar six-fold degeneracy from the ``two-in, two-out'' rule. \textbf{(c)} A ferromagnetic XY model on an octahedron has an accidental eightfold degeneracy corresponding to the spin projections onto the normals of the eight faces (three positive for the face shown). The crystallographically allowed easy planes are represented by red discs, and the spins by black arrows. Only the spins bordering the unique face are pictured for clarity.}
    \label{fig:fig1}
\end{figure}



The key to frustration in ferromagnetic easy plane (FM-XY) models is that introducing a local constraint -- that each spin lies in a plane -- removes the direct contribution to the total energy made by the interaction with spin components \textit{perpendicular} to this plane. This allows the perpendicular projection to decouple, removing a constraint on the global state of the system: analogous to how the third spin on a triangular Ising antiferromagnet (TIA) plaquette is unconstrained by its two neighbours, because of the necessity that it violates one AFM bond and satisfies another. The key feature of such models is therefore that the connectivity of the spins and the connectivity of the individual components of their spins can differ.  Because this form of frustration relies on the projection of neighbouring spins on each other's easy planes, the geometry of the network of the spins, and the relative orientations of their XY planes will be key for determining the behaviour of such spin models. Both of these factors are governed by the crystallography of the lattice that accommodates the spins, and hence we expect crystallographically distinct arrangements to have potentially unique behaviour. For example, an FM-XY model on an isolated octahedron has an eightfold degeneracy corresponding to projections along the different face diagonals, meaning an FM-XY model on an isolated octahedron is frustrated [Fig.~1(c)].


\noindent{\bfseries Designing frustrated local easy-plane ferromagnets}\setlength{\parskip}{12pt}

We consider a remarkably simple Hamiltonian with isotropic ferromagnetic ($J>0$) coupling, and one control parameter (the ratio of the exchange coupling $J$ and the anisotropy term $D$):

\begin{equation}
    \mathcal{H} = -J\sum_{\langle i,j \rangle}\mathbf{S}_i \cdot \mathbf{S}_j -D\sum_i(\mathbf{S}_i \cdot \mathbf{\hat{z}}_i)^2 .
\end{equation}

\noindent The $\mathbf{S}_i$ are classical vector spins of unit length, and the interaction $J$ is between nearest-neighbours $\langle i, j \rangle$ only. We take the easy-plane limit ($-D/J \rightarrow \infty$) and place the spins appearing in $\mathcal{H}$ on a representative set of high-symmetry networks, without considering any further interaction types, external fields, or structural disorder. The existence of a single $J$ and a single $D$ in the Hamiltonian is guaranteed if all sites and bonds are related by crystal symmetry, so the most relevant set of structures for this model is the set of high-symmetry embeddings of semiregular nets \cite{delgado2003, okeeffe2008}. This set encompasses canonical frustrated and unfrustrated nets, and common to extremely uncommon nets, of which we choose a subset of 22 systems representing a variety of magnetic sublattices and pseudospin sites found in real materials. The crystallography of the net embedding dictates the physics: the normals to the easy planes ($\mathbf{\hat{z}}_i$) are set by the allowed principal anisotropy axes of the point symmetry, and the connectivity is determined by the nearest-neighbour radial distance. Our survey reveals a diversity of physics within the set, comprising low-temperature phases from many major classes of magnetic structure, and emergent partial order ranging from zero to three dimensions. We classify the partially ordered phases by the dimensionality of their dominant spin-component correlations at low temperature. The initial survey, using MC simulations and mean-field theory, shows that this FM-XY design paradigm has a richness comparable to its topologically frustrated antiferromagnetic counterparts [Fig.~2].

\begin{figure}[!h]
    \centering
    \includegraphics{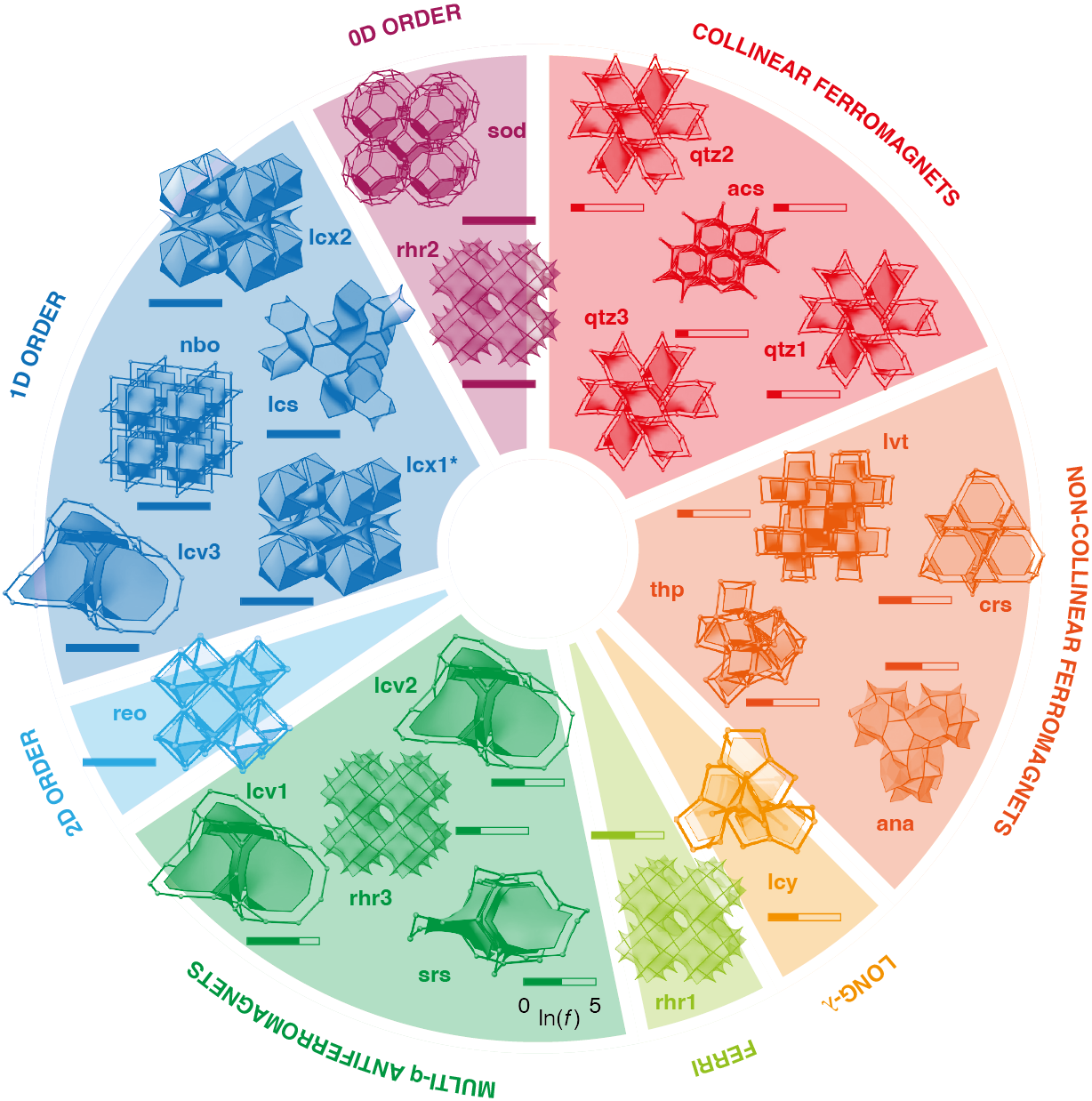}
    \caption{\scriptsize \textbf{Simple ferromagnetic easy-plane models have unexpected structural diversity.} The 22 high-symmetry embeddings of semiregular nets studied (shaded impressions shown) display increasingly complex low-temperature behaviour progressing clockwise in the figure. This encompasses conventional collinear ferromagnets, complex 3D, 2D, and 1D-ordered states, and 0D ordered states with residual entropy. We highlight unconventional 3D order (\textbf{ana}, \textbf{lcy}, and \textbf{lcv1}), a Truchet tiling (\textbf{reo}), disordered rod packings (\textbf{nbo}, \textbf{lcx2}, \textbf{lcv3}, and \textbf{lcs}), and 0D states (\textbf{sod} and \textbf{rhr2}) as illustrative examples below. The colour bar beneath the nets indicates their frustration index $f = zJ/k_\text{B}T_C^{MF}$ calculated from Monte Carlo simulations, on a logarithmic scale. Of the 1D cases, only \textbf{lcx1} (marked *) is explicitly 1D-coupled, the rest are emergent. Net images adapted from the RCSR \cite{okeeffe2008}.}
    \label{fig:fig2}
\end{figure}



The varied behaviour of these models motivates the search for a reliable predictive tool. In some cases, the system geometry allows a trivial FM symmetry breaking, for example, if all spins share the same easy plane orientation. In more complex structures, however, this intuition breaks down, and a more robust predictor is desirable. Similar studies of frustrated classical spin systems have relied on simple mean-field approaches as a diagnostic of frustration \cite{reimers1991,harris1997,shahbazi2008,paddison2024}, which we generalise here to XY models in three dimensions. This approach uses a mean-field-derived free energy expansion to predict phase transitions by analysing an interaction matrix $\mathbf{\Tilde{J}}(\mathbf{q})$, the eigenvalues of which give the energy contribution per squared amplitude of each normal mode to the quadratic free energy, and the eigenvectors of which are the normal modes of the system. The fundamental assumption is that the most energetically favourable mode will dominate the low-temperature structure: an eigenvalue spectrum with maximum eigenvalue $\lambda_{\text{max}} (\mathbf{q})$ corresponding to a mode $\mathbf{\Phi}_i(\mathbf{q})$ at wavevector $\mathbf{q}$ suggests ordering with this wavevector for an $n$ component spin is favourable at a temperature $T_{\text{C}^{\text{MF}}} \approx \frac{1}{n}\lambda_{\text{max}}(\mathbf{q})$. By contrast, degeneracy in the maximum eigenvalue, giving a flat spectrum, is associated with fewer constraints on the low-temperature system, and hence with frustration \cite{reimers1991}. The predictions of mean-field theory [Fig.~3] can be validated against diagnostics from MC simulations: the total spin structure factor $S(\mathbf{q})$ is a signature of the type, length scale, periodicity, and dimensionality of the pairwise spin correlations, and real-space correlation functions $C(\mathbf{r}) = \langle \mathbf{S}(0) \cdot \mathbf{S}(\mathbf{r}) \rangle$ are calculable from the MC configurations. Thermodynamic quantities including magnetic susceptibility $\chi$ and heat capacity $C$ identify phase transitions and bulk behaviour alongside derived quantities such as fourth-order Binder cumulants $U_4$ and energy histograms. In general we find that the mean-field predictions and MC behaviour correlate extremely well, with relatively few exceptions.

\begin{figure}
    \centering
    \includegraphics{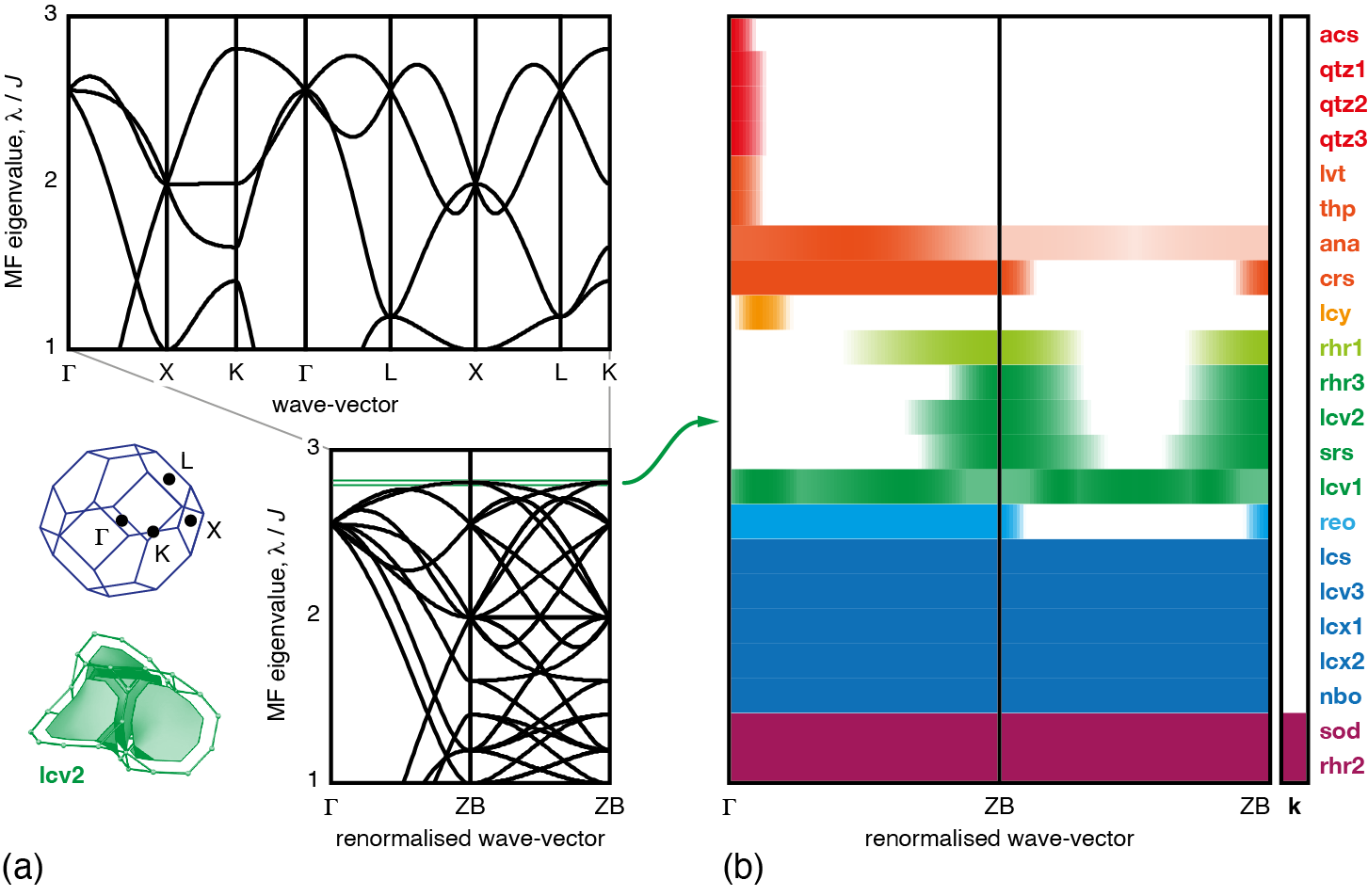}
    \caption{\scriptsize \textbf{Mean-field theory effectively predicts frustration and correlation dimensionality in FM-XY models.} \textbf{(a)} The interaction matrix spectrum of, for example, \textbf{lcv2} predicts magnetic ordering with the ordering vector at the K point (only the top of the spectrum is shown).  Collapsing all unique $\Gamma$--zone boundary (ZB) and zone boundary--zone boundary pathways onto two segments (renormalised by distance along the reciprocal space path) provides a simple diagnostic of the type of order expected. \textbf{(b)} The eigenvalue spectra for all nets are plotted on a colour map with the colour scale normalised to emphasise the top of the spectrum (green guidelines in (a)), which is the region relevant to the expected phase transitions. The most frustrated systems have extensive degeneracies, the mutli-$\mathbf{q}$ structures have multiple peaks, and ferromagnets have strong peaks around $\Gamma$. We can predict the dimensionality of the resulting structure from the degeneracy of maximal eigenvalues in the B.Z.: 2D structures have lines of degenerate eigenvalues, 1D structures have planes, and 0D structures have degeneracy at all $\mathbf{q}$ (we show on the right-hand side the value for the general point $\mathbf k$, see Ref.~\citenum{teng2026}).}
    \label{fig:fig3}
\end{figure}





\noindent{\bfseries Emergent compass interactions}\setlength{\parskip}{12pt}

Frustration in FM-XY models is intimately connected with the well-known compass models \cite{nussinov2015}. Considering the strong anisotropy limit, the Hamiltonian may be recast with each spin in terms of its local XY basis vectors, $\mathbf{\hat{m}}_i, \mathbf{\hat{n}}_i \perp \mathbf{\hat{z}}_i$, such that $\mathbf{S}_i = m_i \mathbf{\hat{m}}_i + n_i \mathbf{\hat{n}}_i$. The key insight arises from the simple fact that any two non-parallel planes share some axis of intersection $\mathbf{\hat{n}}_{ij}$ given by the normalised cross product of their normals, which then also defines their perpendicular vectors $\mathbf{\hat{m}}_{ij}$ anf $\mathbf{\hat{m}}_{ij}'$. Hence any pair of spins $\mathbf{S}_i, \mathbf{S}_j$ may be written as $m_i \mathbf{\hat{m}}_{ij} + n_i \mathbf{\hat{n}}_{ij}$ and $m_j \mathbf{\hat{m}}_{ij}' + n_j \mathbf{\hat{n}}_{ij}$. Utilising that $\mathbf{\hat{m}}_{ij} \cdot \mathbf{\hat{m}}_{ij}' = \mathbf{\hat{z}}_{i}\cdot \mathbf{\hat{z}}_{j}$, one can rewrite $\mathcal{H}$ in the strong-anisotropy limit as:

\begin{equation}
\begin{aligned}
    \mathcal{H} ={}& -J \sum_{\langle i j \rangle} \left[
    (\mathbf{S}_i \cdot \mathbf{\hat{n}}_{ij})
    (\mathbf{S}_j \cdot \mathbf{\hat{n}}_{ij}) \right.
    \left. + (\mathbf{\hat{z}}_i \cdot \mathbf{\hat{z}}_j)
    (\mathbf{S}_i \cdot \mathbf{\hat{m}}_{ij})
    (\mathbf{S}_j \cdot \mathbf{\hat{m}}_{ij}') \right]
\end{aligned}
\end{equation}

\noindent The first term has the form of a generalised compass model \cite{nussinov2015}, where instead of the bond direction $\mathbf{\hat{e}}_i$, one has the common axis of the two planes, set by the local anisotropy. The second term is an additional coupling that drops out of $\mathcal{H}$ if the planes are perpendicular, in which case the FM-XY model reduces to a compass model. The effect of the relative orientation of the planes is therefore to selectively introduce anisotropic exchange. These simple geometric considerations show that FM-XY models provide a way to engineer compass-like frustration by crystal symmetry without explicitly bond-dependent couplings. A particular consequence of such a mapping is the prospective emergence of subsystem symmetries: it may be possible to flip a certain spin component along a line or plane with no effect on the system's energy.



\noindent{\bfseries Dimensional reduction and unconventional order}\setlength{\parskip}{12pt}

Despite their FM interactions and 3D connectivity, most (13 of 22) FM-XY models do not order either ferro- or ferrimagnetically at low enough temperatures. Of the systems displaying unconventional or partial order at the lowest temperatures, structures appear with dimensionality from three down to zero: seven of these systems have emergent correlations with $d < 3$. Beginning with three-dimensional order, we find that easy-plane anisotropy can drive ferromagnetically coupled spins into a range of unusual antiferromagnetic spin textures: for example, the \textbf{lcy} system forms an unsual long-wavelength modulated structure [Fig.~4(a)], and the \textbf{ana} net a complex non-collinear ferromagnetic state [Fig.~4(b)]. In the \textbf{lcv1} system [Fig.~4(c)], a classical spin liquid regime where spins are coherent around three-spin loops gives way to complex 3D partial order at $T^* \approx 0.11$, where the three-spin objects become coherent around the larger, ten-spin loops in the structure. The resulting low-temperature phase has 3D intersecting stripe order in the $\{111\}$ planes, where columns of spins form a triangular lattice, and the effective variable is the spin projection in or out of the column depicted in [Fig.~4(c)]. As a spin between two columns projecting into one is necessarily projecting out of the other, the effective inter-column coupling is antiferromagnetic; it is therefore unsurprising that stripe order is obtained, given the triangular lattice of these columns. This is therefore an example of anisotropy engineering not only the effective strength and geometry of interactions, but the apparent sign. Furthermore, this system has a hierarchy of correlations at different temperatures: order around points (0D) leads to order around loops (1D/2D) which leads to long-range stripe order (3D). 


\begin{figure}
    \centering
    \includegraphics{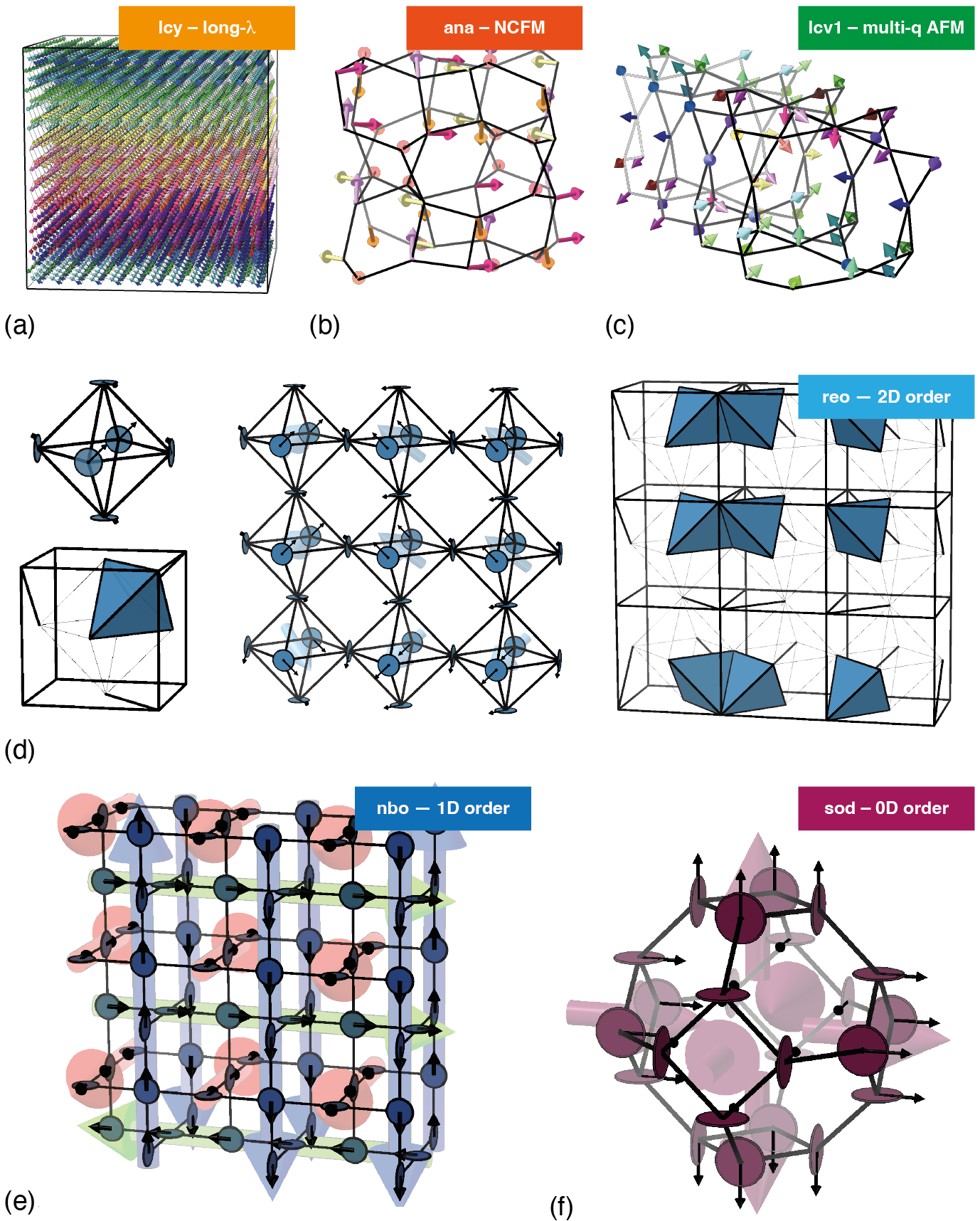}
    \caption{\scriptsize \textbf{Diverse magnetic structures in local easy-plane ferromagnets.} \textbf{(a)} Anisotropy drives a long-wavelength modulated phase in the \textbf{lcy} system as predicted by mean-field theory. \textbf{(b)} \textbf{ana} has a strongly first-order transition to a non-collinear ferromagnetic state. \textbf{(c)} In \textbf{lcv1}, as in other nets, completely ferromagnetic microscopic interactions drive the system into a complex, multi-$\mathbf{q}$ antiferromagnetic state, in this case based on stripe order of columns along $\langle 111 \rangle$ (one column pictured). \textbf{(d)} The \textbf{reo} net is a magnetic Truchet tiling: the local solution for an isolated octahedron selects one unique face, defining a 3D Truchet tile with a unique body diagonal in the cubic atomic unit cell. The coupling between adjacent tiles is via a spin constrained to their shared face. This interaction randomises the component of each tile along the connectivity axis between adjacent cells. This yields a disordered, but correlated tiling where spins in an $xy$ plane have an ordered $z$ component, but have $x$ and $y$ components randomised along $x$ and $y$, respectively. \textbf{(e)} Spontaneous self-assembly forms a $\Pi^*$ rod packing in \textbf{nbo}; each rod is highlighted according to its axis direction. The rod packing is long-range ordered, but adjacent rods are decoupled by their interwoven perpendicular rods, so the polarity of each rod is random. \textbf{(f)} The most extreme example of anisotropy suppressing the dimensionality of correlations: spins in \textbf{sod} organise into rigid four-spin loop structures that are decorrelated from one another. The result is a totally random arrangement of four-spin objects as temperature approaches zero.}
    \label{fig:fig4}
\end{figure}



Mean-field theory predicts the octochlore (\textbf{reo}) net to be frustrated with a degeneracy in the maximum eigenvalue in $\mathbf{\Tilde{J}}(\mathbf{q})$ for all $\mathbf{q}$ between $\Gamma$ and $X$. The easy planes in \textbf{reo} fall within $\{100\}$, so form three mutually perpendicular sets, and the effective Hamiltonian is therefore compass-like. The low-temperature magnetic structure consists of identical building blocks stacked with correlated orientational disorder; the building blocks themselves are the minimum energy solution for an isolated unit cell, which has a net magnetisation along the body diagonal. The orientational disorder arises as these unit cells are linked along any one of the cubic axes $[100]$ by a $(100)$ easy-plane spin, which has zero projection on the axis $[100]$ [Fig.~4(d)]. This means the on-axis component of the local solution is randomised between each cell -- the correlation function $C^z(x,y) = \langle S^z(0,0) S^z(x,y) \rangle$ has a divergent correlation length $\xi$, whereas $C^z(z) = \langle S^z(0) S^z(z) \rangle \approx 0$ for non-zero separation [ED Fig.~3(a)]. In terms of correlation geometry, the system forms a three-dimensional dual of the octahedral spin ice \cite{lieb1967,szabo2022}, where the role of the two partial correlation functions is reversed. The magnetic structure factor $S(\mathbf{q})$ in the $hk0$ plane is in fact almost identical to the static structure factor obtained from square ice \cite{szabo2022}. The presence of independently selectable planar degrees of freedom suggests the ground-state entropy should be sub-extensive, scaling with the edge length and the magnetisation per spin of a finite simulation should vanish as $L^{-1/2}$, in excellent agreement with the fitted exponent of $0.504 \pm 0.002$ [ED Fig. 3(b)].  The sub-extensive nature of the entropy is calculable: for an ensemble of such octahedra of size $L^3$, there are $L$ independently selectable configurations of binary spin projections along each axis, meaning $\Omega = 2^{3L}$ and therefore $S = 3Lk_\text{B} \ln(2)$, giving an entropy that vanishes as $L^2$.  An attractive language for describing such orientationally disordered states is that of a Truchet tiling \cite{truchet1704} or ``procrystal'' \cite{overy2016}, already used effectively to interpret crystallographic structures \cite{meekel2023,windsor2026}, and familiar to all through the two-dimensional example of a QR code. The Truchet tiling deconvolves the correlated orientational disorder into a lattice, motif, and its orientation, subject to matching rules. Here the matching rule is set by the $(100)$ spin -- adjacent tiles share their perpendicular components, because they share this spin at their shared face. Curiously, the local solution on the octahedral tile selects a unique $\{111\}$ face, much like how the local solution in a tetrahedral spin ice selects a unique $\langle 110 \rangle$ edge between two outward-pointing spins \cite{bramwell2001,cornelius2001}. The local solution magnetised along $\langle 111 \rangle$ is an effective ``three in, three out'' rule for the octahedron, where ``in'' and ``out'' refer to if the spins point towards or away from the $\langle 111 \rangle$ axis along the unique diagonal.


Considering now structures where the dominant correlations are of even lower dimensionality, the low-temperature structures of the frustrated \textbf{nbo}, \textbf{lcs}, \textbf{lcx2}, and \textbf{lcv3} nets, all of which show significant degeneracies over planes in the first Brillouin zone in their mean-field interaction matrix spectra, consist of predominantly one-dimensional correlations. In \textbf{nbo} there is a classical spin liquid regime where linear correlations begin to develop, followed by a continuous transition to a line-ordered state. Each spin sits at the centre of a square-planar site with bonds along two of the cubic axes: participating in one rod-like correlation therefore decouples the spin from its other two neighbours. This leaves a low-temperature structure consisting of an ordered interpenetrating array of rods along all three axes [Fig.~4(e)]. This arrangement breaks the body-centred symmetry; it can be described as a $\Pi^*$ rod packing \cite{okeeffe1977, takahiro2022} of polar rods where the \textit{orientation} of the rods is disordered. This strongly correlated state is therefore identifiable by the appearance of diffuse streaks in $S(\mathbf{q})$ concomitant with disorder within planes, and by calculation of the line magnetisation [ED Fig. 4]. A very similar hidden transition occurs in \textbf{lcs}: there is a continuous transition to a system consisting of ``tubes'' of spins, with each spin participating in exactly one tube along one axis. Again adjacent tubes are only coupled via spins perpendicular to the tube polarity, so while the packing of these objects is ordered, their polarity is disordered. In \textbf{lcx2} and \textbf{lcv3}, one-dimensional correlations also arise along all three cubic axes. In each case the easy planes belong to the $\{100\}$ set, and each spin sits at the intersection of a $[010]$ and $[001]$ line correlation. Each spin has a set of four discrete directions, set by the sense $(\pm)$ of the two rods that intersect at its site: each spin is therefore strongly correlated along one dimension in its on-axis component in two distinct directions but without this leading to 3D order: the correlation function for each on-axis component has a divergent correlation length while the radial correlation function for the vector spins decays even at the lowest temperatures. Note how the difference in anisotropy (ED table 3) between \textbf{lcv1}, \textbf{lcv2} and \textbf{lcv3} causes entirely different behaviour, including of different dimensionality.





The most extreme examples of emergent low-dimensionality are found in the low-temperature phases of FM-XY models are found in the \textbf{sod} and \textbf{rhr2} nets, which exhibit full degeneracy in their mean-field spectra over the entire high-symmetry path in the Brillouin zone. These spontaneously assemble into independent finite magnetic objects, mimicking molecular magnets \cite{emersonking2025} and displaying order only in zero dimensions. In \textbf{sod}, at low temperatures all long-range dipolar correlations are totally suppressed by anisotropy. The ground state partitions the net into two sets of sodalite cages related by body centring: one in which spins are ordered perpendicular to the square faces, and one in which they are totally disordered and coplanar. Each spin belongs to two cages of each type. There is a finite canting of these collective variables at finite temperature, but as the system approaches $T^*=0$, the ordering in the faces of the first set creates a four-spin effective Ising degree of freedom in a \textbf{reo} net embedding [Fig.~4(f)]. As these effective degrees of freedom are oriented along the three $\langle 100 \rangle$ axes and possess only approximate $\mathcal{Z}_2$ symmetry on these axes, they are fully decoupled when all interactions are bilinear, because of their mutual orthogonality. The result is that \textbf{sod} is, insofar as its equilibrium configurations appear, an effective ``Ising superparamagnet'' even as $T^* \rightarrow 0$: the structure factor $S(\mathbf{q})$ is just the form factor of the collective spin variable, and the spin--spin correlation function is a step function: $C(r_{\text{NN}} \leq r \leq r_{\text{NNN}}) = 0.5$ and $C(r > r_{\text{NNN}}) = 0$, reflecting the perfect correlation within (half of) the faces, and the total decoupling from the rest of the system. The independence of these collective variables leaves the system with a residual entropy given by a simple counting argument: $S = \frac{N}{4} k_{\text{B}} \ln(2)$. A near-identical phenomenon is observed in \textbf{rhr2}, but the collective Ising variables are spins around puckered four-membered rings, rather than square faces; again the correlation function $C(r)$ is a step function, and there is the same residual entropy. The models have almost identical transition temperatures, heat capacity, and susceptibility data, despite different structures and anisotropy; this points to an as-yet undetermined deeper connection between the two. These results are particularly intriguing because a pristine system of this type has a perfectly degenerate ground state manifold, dominated by disordered configurations; the similarity between the behaviour of the two very different nets and the ability of mean-field theory to predict this behaviour suggests a route to engineer this type of decoupling.




\noindent{\bfseries Towards material realisations}\setlength{\parskip}{12pt}


Experimental realisations of these models will either be magnetic or pseudospin systems. For direct magnetic realisations, the key components are network geometry, ferromagnetic coupling, and local easy-plane anisotropy. The first requirement may be realised comparatively easily either in established families of condensed phases, including the antiperovskite B site (\textbf{reo}) \cite{takenaka2009}, pyrochlores (\textbf{crs}) \cite{bramwell2001}, and the garnet hyperkagome sublattice (\textbf{lcv}) \cite{petrenko1998}, or through reticular synthesis of metal-organic frameworks (MOFs) \cite{yaghi2003}. Ferromagnetic coupling may be engineered by suitable choice of metal coordination geometries, including judicious choice of MOF linkers. It is important to realise that superexchange interactions depend on chemical connectivity and not the radial distance criterion employed here: in many cases these will align, but they may not. Anisotropy is rather more difficult to engineer, requiring strong spin-orbit coupling effects in conjunction with particular crystal field symmetry, or in rare cases it may be achieved indirectly by particular combinations of symmetry and dipolar interactions, such as in the canonical spin liquid gadolinium gallium garnet \cite{paddison2015}. Inclusion of dipolar, Dzyaloshinskii-Moriya, or further neighbour exchange interactions in real materials will add even further complexity to these models, although it must be stressed that nearest-neighbour bilinear exchange as considered here is typically the strongest and most physically relevant interaction in most magnetic insulators. The large accidental degeneracy from such an interaction suggests that weaker perturbations in such materials, such as the interactions discussed above, could drive interesting physical phenomena in real systems even if the degenerate configurations discussed here may only be taken as a starting point. 



The study of magnetic systems has frequently served as a springboard for understanding other complex phenomena emerging from coupled degrees of freedom; it is the beauty of statistical physics that such models developed for magnetism are in practice agnostic about the physical origins of the couplings and degrees of freedom in the system. Clear parallels exist between an XY spin, representing a continuous, internal degree of freedom coupled to the crystallographic environment, and many disparate chemical and physical problems \cite{simonov2020}. Furthermore, a bilinear coupling is a generic measure of the similarity of two vector degrees of freedom, and frequently appears as the first term in series expansions of more complex interactions of the form $J(\mathbf{S}_i, \mathbf{S}_j) \approx J_1(\mathbf{S}_i \cdot \mathbf{S}_j) + J_2 (\mathbf{S}_i \cdot \mathbf{S}_j)^2 + ...$. The FM-XY models discussed here can map to any system where a continuous internal degree of freedom with a local crystallographically determined basis where interactions can be cast in the form $J(\mathbf{S}_i \cdot \mathbf{S}_j)$ above. One such example is that of orbital ordering, where the orbital degree of freedom or local distortion space can be represented by a pseudospin \cite{brink2004,tokura2000,nussinov2015}, or in amphidynamic frameworks \cite{su2021}, rotator phases \cite{ungar1985}, and molecular machines \cite{senn2022}, where the pseudospin can represent the angular degree of freedom of a rotating ligand \cite{vogelsberg2012} or an electric dipole. Whether in magnetic or pseudospin systems, our results demonstrate that the dimensionality and form of the diverse order in FM-XY systems that map need not be imposed by the atomic structure, but may be engineered crystallographically.




\section*{Methods}

\noindent{\bfseries Selection of systems studied}\setlength{\parskip}{12pt}

Each system studied is the highest-symmetry embedding of its corresponding chemical net, as enumerated in the Reticular Chemistry Structural Resource database (RCSR) \cite{delgado2003,okeeffe2008}. There are 47 such nets, of which 43 are compatible with easy-plane anisotropy (vertex symmetry is not cubic). This requirement arises because the site must have definable principal anisotropy axis, typically the highest-order axis passing through the site. We chose a representative subset of the semiregular nets based on the requirement of a simple radial bond criterion and chemical feasibility, settling on 15. Of these, two (\textbf{qtz} and \textbf{lcv}) have point symmetry $222$ and one (\textbf{rhr}) has $mm2$, both of which leave three possible unique axes [ED Table 3], and one (\textbf{lcx}) is chemically realised only as a next-nearest-neighbour (NNN) net, so both the NN and NNN nets are included. These additions make for 22 systems studied in all.

\noindent{\bfseries Monte Carlo simulations}\setlength{\parskip}{12pt}

Monte Carlo (MC) simulations were used to generate spin configurations and thermodynamic quantities over a range of temperatures, and for a range of supercell sizes from $2\times2\times2$ up to $12\times12\times12$ with periodic boundary conditions. Simulated annealing from $T^* = k_\text{B}T/J = 4$ to $T^* = 0.01$ was used, enforcing the strong-anisotropy constraint by sampling spin moves only from the easy plane. A combination of the Metropolis algorithm \cite{metropolis1953} with over-relaxation moves was employed, and where possible a cluster algorithm was additionally employed as appropriate. A standard MC move comprised randomly rotating the spin through an angle $\theta$ in its easy plane, where the sampling range is adjusted during the simulation to achieve an acceptance probability $\approx 0.5$. Over-relaxation moves comprise reflecting the spin in its local field projected into the easy plane. Cluster moves comprise flipping the projection of spins along an axis $\mathbf{\hat{r}}$ [$\mathbf{S}_i \rightarrow \mathbf{S}_i - 2(\mathbf{S}_i \cdot \mathbf{\hat{r}}) \mathbf{\hat{r}}$] once the cluster has reached its fullest extent, with spin $j$ neighbouring a spin $i$ within the cluster being added to the cluster with a probability $P = 1 - \exp(-x)$ where $x = 2 \beta J(\mathbf{S}_i \cdot \mathbf{\hat{r}})(\mathbf{S}_j \cdot \mathbf{\hat{r}}) > 0$. Cluster moves are only appropriate for...

At each temperature, there was an initial equilibration phase where the spin autocorrelation time $\tau$ for was estimated. The second equilibration phase consisted of a buffer of $\mathcal{O}(10)\tau$ where the system was left to evolve. A measurement phase then began, taking $\mathcal{O}(10^2)$ measurements on the system, spaced by $\mathcal{O}(10\tau)$ Monte Carlo time. The Jackknife error $\sigma_x = \sqrt{\frac{R-1}{R} \sum_k [x(k)-\bar{x}]^2}$ where $R$ is the number of measurements indexed by $k$ and $x$ is the quantity, with $\bar{x}$ being its average, was calculated; in any case, the errors are so small as to be effectively zero for almost all systems and temperatures. At each temperature, the susceptibilities $\chi / N = (\langle|\mathbf{m}|^2\rangle-\langle|\mathbf{m}|\rangle^2)/T$ and $\chi ' /N = \langle|\mathbf{m}|^2\rangle/T$ and the heat capacity $C = $ were calculated using the canonical fluctuation-dissipation equations. The susceptibility $\chi$ is meaningful below the critical temperature, and $\chi '$ above. Energy histograms $P(E)$ and (where appropriate) 4th-order Binder cumulants $U_4 = 1 - \langle M^4 \rangle / 3 \langle M^2 \rangle ^2$ were also calculated for net magnetic systems, where $M = |\mathbf{M}|$ is the magnitude of the magnetisation.

Spin configurations created from MC simulations were used to calculate the total magnetic structure factor $S(\mathbf{q}) = |\sum_i \mathbf{S}_i \exp[{\rm i}(\mathbf{q} \cdot \mathbf{r}_i)]|^2$, normalised to its maximum intensity, using the \textsc{Scatty} software package \cite{paddison2019}. For these purposes, in disordered systems, averages were taken directly over $\mathcal{O}(10)$ independent configurations, in ordered systems averaging first used global rotations to align the ordering wavevectors before averaging. No further averaging or symmetrising was performed. Analysis codes to calculate radial correlation functions $C(r) = \langle \mathbf{S}(0) \cdot \mathbf{S}(r) \rangle$, component-resolved correlation functions $C^\alpha(\beta) = \langle S^\alpha(0)S^\alpha(\beta) \rangle$, order parameters, and to use the calculated observables and cumulants to analyse bulk behaviour and phase transitions were written as required in Python.


\noindent{\bfseries Mean-field theory}\setlength{\parskip}{12pt}

Mean-field (MF) theory was used; the method is a straightforward generalisation of the application of MF theory to classical XY spins in two dimensions \cite{shahbazi2008}, and similar to that used for Heisenberg spins in related studies \cite{reimers1991, harris1997, paddison2024}. By expanding the MF free energy in terms of the Fourier components of the site-dependent effective field, the quadratic forms in the free energy expansion have the structure of a matrix multiplication: making a change of basis to the normal modes of the system removes any cross terms and allows the second-order contribution to the free energy $f^{(2)}$ to be written:

\begin{equation}
    f^{(2)} = \frac{1}{2}\sum_{\mathbf{q},i} (nT-\lambda_i(\mathbf{q})) |\phi_i(\mathbf{q})|^2.
\end{equation}

\noindent Here $n$ is the dimension of the spin, $\lambda(\mathbf{q})_i$ is the $i^{\text{th}}$ eigenvalue and $\phi_i(\mathbf{q})$ is the amplitude of the $i^{\text{th}}$ normal mode of the \textit{interaction matrix} $\mathbf{\Tilde{J}}(\mathbf{q})$. For a three-dimensional system with $N$ spins in the unit cell, this is a $3N \times 3N$ Hermitian matrix of the form:

\begin{equation}
    \mathbf{\tilde{J}}(\mathbf{q}) =\begin{pmatrix} 
    D_{11} & J_{12} & ... & J_{1n} \\ 
    J_{21} & D_{22} & & J_{2n} \\
    \vdots & & \ddots & \vdots \\
    J_{n1} & J_{n2} & ...& D_{nn}
    \end{pmatrix}.
\end{equation}

\noindent Each entry is a $3 \times 3$ block representing the coupling between a spin $i$ and a spin $j$, with the diagonal blocks representing the single-ion anisotropy by the outer product of the anisotropy vector $D_{ii} = D (\mathbf{\hat{z}}_i \mathbf{\hat{z}}_i^{\rm T})$ and the off-diagonal blocks representing the interactions by $J_{ab} = I_3 \sum_{\langle i,j \rangle} J_{ij}\exp[{\rm i} \mathbf{q}\cdot (\mathbf{r}_i - \mathbf{r}_j)]$. Examining the easy-plane limit with $-D/J \rightarrow \infty$ this way, rather than projecting onto the $2N$-dimensional subspace, allows the analysis to smoothly connect between the Heisenberg and easy-plane limits (accessed numerically by setting $D/J = -10^6$). All the MF analysis is based on numerical diagonalization of such matrices using the net embedding structures from the RCSR \cite{okeeffe2008} as the atomic structure; numerical diagonalisation was performed for a sequence of $D/J$ ratios approaching the easy-plane limit to ensure convergence of the eigenvalue spectrum. For figure (3), the matrix $\mathbf{\tilde{J}}(\mathbf{q})$ was diagonalised along the appropriate high-symmetry path for the crystal system of the high-symmetry embedding of the relevant net. Each unique high symmetry $\Gamma$-boundary and boundary-boundary path was then overlaid, and a colourmap constructed to emphasise the dispersion of the maximum eigenvalue branch across the overlaid directions.


\begin{addendum}
 \item [Acknowledgements] This research was supported financially by the UKRI through Frontier Research Grant EP/Z534031/1, and the Royal Society through the Faraday Discovery Fellowships Fund, provided by DSIT. We thank A. E. Stones (Oxford) for useful discussions, and J. A. M. Paddison both for early discussions on the topic and for providing useful codes that formed the basis of our MC programs.
 \item[Competing Interests] The authors declare that they have no competing financial interests.
 \item[Correspondence] Correspondence and requests for materials should be addressed to andrew.goodwin@chem.ox.ac.uk.
\end{addendum}

\section*{References}

\bibliography{mybib}

\end{document}